\documentclass[journal,12pt,onecolumn,draftclsnofoot]{IEEEtran}
\usepackage[T1]{fontenc}
\usepackage[utf8]{inputenc}
\usepackage{amsmath,amsthm,mathtools}
\usepackage{newtxtext,newtxmath}
\usepackage{microtype,booktabs,array,enumitem}
\usepackage{cite}
\usepackage{tikz}
\definecolor{cutink}{RGB}{24,72,104}
\definecolor{cutlight}{RGB}{192,220,237}
\tikzset{
  site/.style={circle,draw=black!80,fill=white,line width=.65pt,
    inner sep=0pt,minimum size=17pt,font=\small},
  target/.style={site,fill=cutlight,draw=cutink,line width=1.2pt},
  link/.style={draw=black!70,line width=.85pt},
  crossed/.style={draw=cutink,line width=1.65pt},
  uncut/.style={draw=black!55,densely dashed,line width=.75pt},
  figtext/.style={font=\small,inner sep=2pt}
}
\usepackage[hidelinks,pdfdisplaydoctitle=true,pdfauthor={Ofek I. Cohen},
 pdftitle={The Five-Party Schmidt-Rank Cone and Four-Party R\'enyi-0 Inequalities}]{hyperref}
\usepackage{bookmark}
\usepackage[capitalise,noabbrev]{cleveref}
\setlist{leftmargin=*}
\newtheorem{theorem}{Theorem}
\newtheorem{lemma}[theorem]{Lemma}
\newtheorem{proposition}[theorem]{Proposition}
\newtheorem{corollary}[theorem]{Corollary}
\theoremstyle{remark}
\newtheorem{remark}[theorem]{Remark}
\newcommand{\cuts}{\mathcal B}
\newcommand{\R}{\mathbb R}
\newcommand{\C}{\mathbb C}
\newcommand{\comp}{^{\mathrm c}}
\newcommand{\tr}{\operatorname{Tr}}
\newcommand{\rk}{\operatorname{rank}}
\newcommand{\cone}{\operatorname{cone}}
\newcommand{\id}{\mathrm I}
\newcommand{\rowid}[1]{\textup{(F#1)}}
\newcommand{\arxiv}[1]{\href{https://arxiv.org/abs/#1}{arXiv:#1}}
\colorlet{proofink}{black} \AddToHook{env/IEEEproof/begin}{\color{proofink}}
\title{The Five-Party Schmidt-Rank Cone and Four-Party R\'enyi-0 Inequalities}
\author{Ofek I. Cohen%
  \thanks{Ofek I. Cohen is with Tel Aviv University.}%
}
\begin{document}
\maketitle

\begin{abstract}
A pure state of five parties has fifteen Schmidt ranks, one for each
bipartition. We specify all homogeneous linear inequalities among
their logarithms. The closed convex cone generated by these vectors, over
arbitrary finite local dimensions, has 210 facets in eleven families
under permutations of the parties. By purification, the same list provides
all homogeneous linear inequalities for the R\'enyi entropies of order
zero of four-party mixed states. Together, fractional-cover
inequalities for marginal supports and four-party rank inequalities
applied after grouping two of the five parties imply exactly ten of
the eleven facet families. We derive the remaining family using local
filtering and strong subadditivity. We also show that a vector
belongs to the cone if and only if it is the coordinatewise maximum
of the cut functions of at most fifteen graphs on the five parties
with nonnegative edge weights.
\end{abstract}


\section{Introduction}\label{sec:intro}
How large can the Schmidt rank across $\{A,B\}\mid \{C,D,E\}$ be if we have the
ranks across other cuts of the same state? The ranks at $A$ and $B$
already provide one answer. The support on $\{A,B\}$ lies in the tensor product
of the two individual supports, and thus $r_{\{A,B\}}\le r_{\{A\}} r_{\{B\}}$.

Assume instead that we have $r_{\{A\}},r_{\{B,C\}},r_{\{B,D\}}$ and $r_{\{B,E\}}$. Each
of these four cuts separates $A$ from $B$. None of the last three
isolates $B$, yet all four ranks together yield the bound
\[
 r_{\{A,B\}}^2\le r_{\{A\}}\,r_{\{B,C\}}\,r_{\{B,D\}}\,r_{\{B,E\}}.
\]
This is \rowid{11} in \cref{tab:facets}. We derive it through local filtering
and strong subadditivity. In the converse, it ensures that the weight
$x_{\{A,B\}}$ can be split between $A$ and $B$ within their respective bounds.

\subsection{Rank Vectors and the Main Result}\label{sec:rank-vectors}
For $n\ge2$, let $V=\{1,\ldots,n\}$ index the parties. Let $\cuts$ be the
set of $2^{n-1}-1$ unordered nontrivial cuts of $V$. We count each cut
$S\mid S\comp$ once and take either side to index its coordinate.

Let $d_i$ be the local dimension of party $i$. For a nonzero tensor
$X$, let $r_S(X)$ be the rank of its $S$-flattening, the matrix with row
indices in $S$ and column indices in $S\comp$. We define the log-rank
vector $x(X)$ and the closed convex cone $C_n$ by
\begin{equation}\label{eq:cone}
 \begin{gathered}
 x_S(X)=\log_2 r_S(X),\qquad x(X)=\bigl(x_S(X)\bigr)_{S\mid S\comp\in\cuts},\\
 C_n=\overline{\cone\left\{x(X)\;\middle|\;0\ne X\in\bigotimes\nolimits_{i=1}^{n}\C^{d_i},
 \quad d_i\in\mathbb Z_{\ge 1}\ (1\le i\le n)\right\}}\subseteq\R^{\cuts}.
 \end{gathered}
\end{equation}
Here $\cone$ takes finite nonnegative linear combinations. The bar denotes closure. We set
$x_\varnothing=x_V=0$ and drop $X$ when fixed. Entropies are measured in bits. We write $\ln$ for natural logarithms.

The log-rank vectors and $C_n$ satisfy exactly the same homogeneous linear
inequalities. Indeed, if $a\cdot x\geq 0$ holds for every log-rank vector,
then by linearity it holds for every finite nonnegative linear combination
of such vectors, and by continuity it holds for their limits. The converse
holds since every log-rank vector belongs to $C_n$.
Exponentiating yields multiplicative rank bounds.\looseness=-1

For $n=5$, we label the parties $A,B,C,D,E$ and index each cut by its smaller side.
In \cref{tab:facets}, rows \rowid{1}--\rowid{6} bound the five singleton coordinates
and \rowid{7}--\rowid{11} the ten pair coordinates.

\begin{table}[t]
\centering
\caption{Each row stands for one family (orbit) of facet inequalities of $C_5$ formed by permuting the five party labels.
The size column indicates the number of the distinct inequalities in each orbit. Complementary subsets are identified.}
\label{tab:facets}
\medskip
\renewcommand{\arraystretch}{.91}
\begin{tabular}{@{}clrl@{}}
\toprule
 & Representative & \multicolumn{1}{c}{Size} & Source of validity\\
\midrule
\rowid{1} & $x_{\{A\}}\le x_{\{A,E\}}+x_{\{E\}}$ & 20 & Tensorial reduction\\
\rowid{2} & $x_{\{A\}}\le x_{\{B,C\}}+x_{\{D,E\}}$ & 15 & Tensorial reduction\\
\rowid{3} & $2x_{\{A\}}\le x_{\{A,B\}}+x_{\{A,C\}}+x_{\{B,C\}}$ & 30 & Tensorial reduction\\
\rowid{4} & $2x_{\{A\}}\le x_{\{A,B\}}+x_{\{A,C\}}+x_{\{A,D\}}$ & 20 & Singleton cover\\
\rowid{5} & $3x_{\{A\}}\le x_{\{A,B\}}+x_{\{A,C\}}+x_{\{A,D\}}+x_{\{A,E\}}$ & 5 & Tensorial reduction\\
\rowid{6} & $3x_{\{A\}}\le 2x_{\{A,B\}}+x_{\{B,C\}}+x_{\{B,D\}}+x_{\{B,E\}}$ & 20 & Tensorial reduction\\
\midrule
\rowid{7} & $x_{\{A,B\}}\le x_{\{A\}}+x_{\{B\}}$ & 10 & Subadditivity\\
\rowid{8} & $x_{\{A,B\}}\le x_{\{C,D\}}+x_{\{E\}}$ & 30 & Subadditivity\\
\rowid{9} & $x_{\{A,B\}}\le x_{\{A,C\}}+x_{\{B,C\}}$ & 30 & Split cuts\\
\rowid{10} & $2x_{\{A,B\}}\le x_{\{C,D\}}+x_{\{C,E\}}+x_{\{D,E\}}$ & 10 & Tensorial reduction\\
\rowid{11} & $2x_{\{A,B\}}\le x_{\{A\}}+x_{\{B,C\}}+x_{\{B,D\}}+x_{\{B,E\}}$ & 20 & Split cuts\\
\bottomrule
\end{tabular}
\end{table}

\pagebreak
\emph{Dimension and facets.}
The dimension of a convex cone $C\subseteq\R^d$ is
$\dim C:=\dim(\operatorname{span} C)$. The cone is \emph{full-dimensional}
if its span is $\R^d$.

For $a\in\R^d$ with $a\ne 0$, the points satisfying $a\cdot x\ge 0$
make up a closed \emph{half-space}. A \emph{half-space description} of $C$
is a system of such inequalities whose common solution set is exactly $C$.
In part~(b) below, this means
\[
 C_5=\bigcap_{\ell=1}^{210}
 \underbrace{\{x\in\R^{15}:a_\ell\cdot x\ge 0\}}_{\text{half-space}}.
\]
Here $a_\ell\cdot x$ is the right-hand side minus the left-hand side of
the $\ell$th distinct inequality derived by relabeling \cref{tab:facets}.
For example, \rowid{7} yields $x_{\{A\}}+x_{\{B\}}-x_{\{A,B\}}\ge 0$.
The description is \emph{irredundant} if dropping any one inequality
enlarges the intersection. A valid inequality $a\cdot x\ge 0$ defines
a \emph{facet} of $C$ if the set of points in $C$ where equality holds
has dimension $\dim C-1$.
For the results on polyhedra and linear programming duality applied throughout,
refer to Schrijver~\cite[Chs.~7--9]{Schrijver}.

\emph{Graph cuts.}
On the vertex set $V$, attribute a weight $w_{\{i,j\}}\ge 0$ to each
unordered pair of distinct parties, taking zero for missing edges.
Let $\delta S$ be the set of pairs with exactly one endpoint in $S$.
The \emph{cut function} specifies the total weight crossing the cut,
\[
 g_w(S)=\sum_{e\in\delta S}w_e
       =\sum_{\substack{i\in S\\j\in S\comp}}w_{\{i,j\}}.
\]
For part~(c), consider $m$ such graphs on $A,B,C,D,E$, where $1\le m\le 15$.
If their weights are $w^1,\ldots,w^m$, the \emph{coordinatewise maximum}
of their cut functions is the vector $x$ defined by
\[
 x=\left(\max_{1\le k\le m}g_{w^k}(S)\right)_{S\mid S\comp\in\cuts}
 \in\R^{15}.
\]
Different graphs may attain the maximum for different cuts.

\begin{theorem}[Five-party classification]\label{thm:main}\leavevmode
\begin{enumerate}[label=\textup{(\alph*)},ref=\thetheorem(\alph*),nosep]
\item\label[theorem]{thm:main-dimension}
The cone $C_5$ is full-dimensional in $\R^{15}$.
\item\label[theorem]{thm:main-facets}
Permuting the party labels in the eleven inequalities of \cref{tab:facets}
provides an irredundant half-space description of $C_5$. There are exactly
$210$ distinct facets.
\item\label[theorem]{thm:main-graphs}
A vector $x\in\R^{15}$ belongs to $C_5$ if and only if there exist
$1\le m\le 15$ graphs on the five parties, with nonnegative edge weights,
whose cut functions have coordinatewise~maximum~$x$.
\end{enumerate}
\end{theorem}

\pagebreak
\emph{States and marginals.}
For any finite set $V$ of parties, a state $\rho$ is a positive semidefinite operator
of trace one on $\bigotimes_{i\in V}\C^{d_i}$, with arbitrary finite local dimensions.
It is pure if it has rank one and mixed otherwise. A unit vector $Z$ encodes the pure state
$ZZ^*$, where $^*$ denotes the adjoint. For $J\subseteq V$, the marginal
$\rho_J=\tr_{V\setminus J}\rho$ is computed by tracing out the parties lying outside $J$.
In particular, $\rho_V=\rho$ and $\rho_\varnothing=1$.
\par\emph{R\'enyi entropy of order zero.} For a state $\rho$ on $\{A,B,C,D\}$, define
\[
 H_0(\rho_S)=\log_2\rk(\rho_S),\qquad
 h(\rho)=\bigl(H_0(\rho_S)\bigr)_{\varnothing\ne S\subseteq \{A,B,C,D\}}
 \in\R^{15}.
\]
In a homogeneous linear inequality
\[
 a\cdot h(\rho)=\sum_{\varnothing\ne S\subseteq \{A,B,C,D\}}a_S H_0(\rho_S)\ge 0,
\]
the coefficient vector $a\in\R^{15}$ is fixed independently of $\rho$
and the local dimensions.

\emph{Purification and cuts.}
A \emph{purification} of $\rho$ is a unit vector $X$ on $\{A,B,C,D,E\}$ such
that $\tr_{\{E\}}(XX^*)=\rho$.
For each nonempty $S\subseteq \{A,B,C,D\}$, write $M_S$ for the $S$-flattening
of $X$.

Each cut has a unique side $S$ that does not contain $E$. These sides are
precisely the fifteen nonempty subsets of $\{A,B,C,D\}$.
To translate a row of \cref{tab:facets} into a four-party R\'enyi-0 entropy
inequality, first permute the five party labels and then replace each cut
coordinate by $H_0(\rho_S)$ with this choice of side. On the cut
$\{B,E\}\mid \{A,C,D\}$, for example, $x_{\{B,E\}}$ is read as $H_0(\rho_{\{A,C,D\}})$.

\begin{corollary}[Four-party R\'enyi-0 inequalities]\label[corollary]{cor:renyi}
The inequality $a\cdot h(\rho)\ge 0$ holds for every four-party
state $\rho$ if and only if it is a nonnegative
linear combination of the $210$ translated inequalities from
\cref{tab:facets}. In particular,
\[
 \rk(\rho_{\{A,B\}})^2\le
 \rk(\rho_{\{A\}})\,\rk(\rho_{\{B,C\}})\,\rk(\rho_{\{B,D\}})\,\rk(\rho_{\{A,C,D\}}).
\]
\end{corollary}
\begin{IEEEproof}
With a spectral decomposition $\rho=\sum_i p_i u_i u_i^*$, pick
orthonormal vectors $e_i$ on $E$. The unit vector
$X=\sum_i\sqrt{p_i}\,u_i\otimes e_i$ purifies $\rho$ because tracing
out $E$ cancels out the cross terms in $XX^*$.
For each nonempty $S\subseteq \{A,B,C,D\}$,
tracing out $S\comp$ contracts the column indices of $M_S$, and thus
$\rho_S=M_SM_S^*$. Since $\rk(M_SM_S^*)=\rk M_S$, we conclude that
$H_0(\rho_S)=x_S(X)$.

Conversely, normalize any nonzero five-party tensor $X$ and trace out
$E$ to get $\rho$. Normalization preserves all flattening ranks, and therefore
$h(\rho)=x(X)$ under the same identification. Thus $C_5$ is the closure
of the cone generated by the entropy vectors.
From \cref{thm:main-facets} and polyhedral duality, the translated
inequalities generate its dual cone. Exponentiating the translated
form of \rowid{11} yields the stated bound.
\end{IEEEproof}

\subsection{Prior Work}
Linden, Mosonyi and Winter~\cite[Sec.~VI]{LMW} stressed the special role of
order zero in the study of R\'enyi entropy inequalities. Cadney, Huber, Linden
and Winter~\cite{CHLW} derived the four-party bounds on singleton ranks
and conjectured the remaining inequality needed for the four-party cone.
Song, Chen, Sun and Hu~\cite{SCSH} established that inequality, represented here
by \rowid{9} after grouping two parties. They also established multipartite
inequalities and asked about further extensions.

Gromov's tensorial reduction inequality~\cite[Sec.~5.8]{Gromov} results in
bounds from fractional partitions. In a fractional partition each site
has total weight exactly one. We work with fractional covers, which allow
that weight to exceed one. This distinction makes a difference for \rowid{4}.
In \cref{sec:separation} we demonstrate that even the cover bounds on all subsystems,
together with all grouped four-party inequalities, still miss \rowid{11}.

\subsection{Proof Strategy}
In \cref{sec:validity} we establish nine rows of \cref{tab:facets} by
distributing a subsystem's log rank among its sites. For \rowid{9} and
\rowid{11}, we use local filtering, that is, separate invertible linear
transformations at $A$ and $B$, followed by a limiting argument. We then
use strong subadditivity of the von Neumann entropy.

For the converse in \cref{thm:main-facets}, fix a vector satisfying all relabelings of
\cref{tab:facets}. For each cut, we look for a graph whose cut function agrees with the
corresponding coordinate of the vector and satisfies all fourteen other bounds.
\Cref{sec:graph} shows why taking the maximum of the resulting cut functions puts the vector in $C_5$. In \cref{sec:complete} we
build a star for a singleton. For a pair, we start with the graph in
\cref{fig:paircuts}(a) and show how to choose its six weights. This proves
\cref{thm:main-graphs}. \Cref{sec:irredundancy} proves full dimensionality and irredundancy.
\Cref{sec:separation} exhibits a vector satisfying the earlier bounds but violating \rowid{11}.

\section{Supporting a Cut by a Weighted Graph}\label{sec:graph}
\begin{figure}[!ht]
\centering
\begin{tikzpicture}[x=1cm,y=1cm]
\begin{scope}
  \node[target] (a) at (0,0) {$A$};
  \foreach \p/\x/\y in {B/-1.42/0.94,C/1.42/0.94,D/-1.42/-0.94,E/1.42/-0.94}{
    \node[site] (\p) at (\x,\y) {$\p$};
    \draw[link] (a)--(\p);
  }
  \node[figtext] at (0,-1.77) {(a) $\ \{A\}\mid \{B,C,D,E\}$};
\end{scope}
\begin{scope}[xshift=7cm]
  \node[target] (u) at (-2.05,0) {$A$};
  \node[target] (v) at ( 2.05,0) {$B$};
  \foreach \p/\y in {C/1.12,D/0,E/-1.12}{
    \node[site] (s\p) at (0,\y) {$\p$};
    \draw[link] (u)--(s\p)--(v);
  }
  \node[figtext] at (0,-1.77) {(b) $\ \{A,B\}\mid \{C,D,E\}$};
\end{scope}
\end{tikzpicture}
\caption{Possible edges of a supporting graph. The shaded vertices show
the target set. Every depicted edge crosses the target cut, so the cut value
is the total edge weight. Individual weights may vanish.}
\label{fig:targets}
\end{figure}
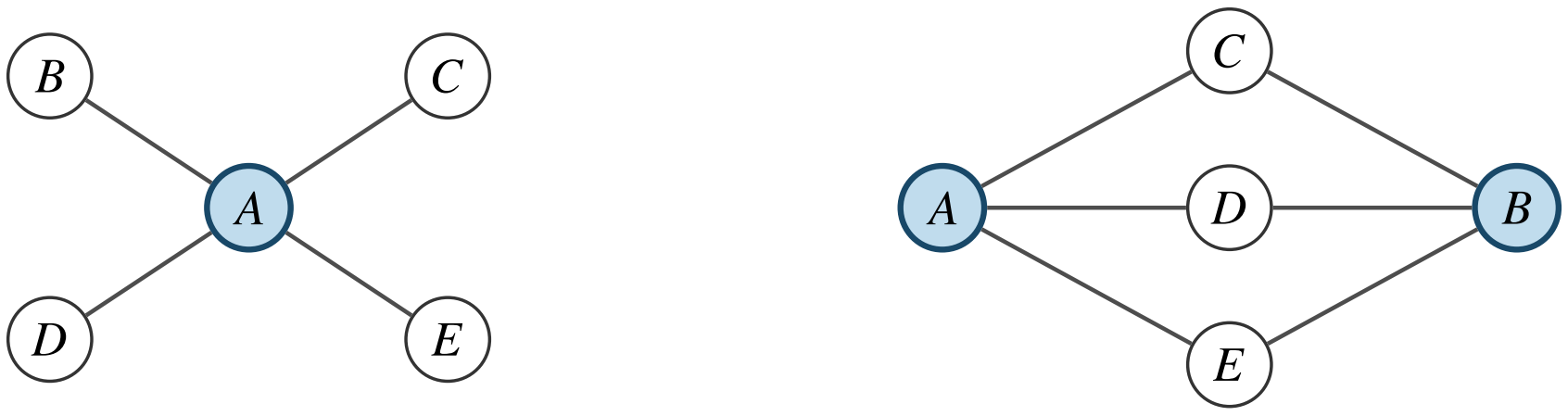

We return to an arbitrary number $n\ge 2$ of parties. Fix
$x\in\R^{\cuts}$ and a target cut $S\mid S\comp\in\cuts$.
In the notation of \cref{sec:rank-vectors}, a weighting $w$
\emph{supports $x$ at $S\mid S\comp$} if
\[
 g_w(S)=x_S,\qquad g_w(T)\le x_T\quad(T\mid T\comp\in\cuts).
\]
We can set all weights outside $\delta S$ to zero. This leaves the
target value unchanged and can only lower the other cut values.
\Cref{fig:targets} depicts the two possibilities on five parties.
Let $D_n$ be the set of vectors with a supporting graph at every
nontrivial cut.

A \emph{fractional cut cover} of $S\mid S\comp$ gives a weight $\lambda_T\ge0$ to each
cut $T\mid T\comp\in\cuts$. For each edge in $\delta S$, the cuts separating its endpoints need to have total weight at least one.
For a supporting graph, summing $g_w(T)\le x_T$ with these weights
counts each target edge at least once. For $x\ge0$, linear programming duality
confirms that the resulting bounds suffice.
To realize the maximum in $C_n$, we draw on tensor products
to add edge contributions. Forming direct sums adds the ranks across each cut.
After taking logarithms, rescaling, and passing to the limit, the largest
contribution fixes the resulting cut value. Tensor products multiply
local dimensions, while direct sums add them. Both constructions are allowed
since $C_n$ is defined over arbitrary finite local dimensions.

\begin{proposition}\label[proposition]{prop:duality}
The following characterizations of $D_n$ agree.
\begin{enumerate}[label=\textup{(\roman*)}]
\item Each cut has a supporting graph.
\item The vector is a coordinatewise maximum of at most $|\cuts|$ nonnegative
weighted graph cut functions on $V$.
\item The vector is nonnegative and for each cut $S\mid S\comp\in\cuts$ satisfies
\begin{equation}\label{eq:cover}
 x_S\le\sum_{T\mid T\comp\in\cuts}\lambda_T x_T
 \quad\text{whenever}\quad
 \lambda\ge0,\quad
 \sum_{T\mid T\comp\in\cuts,\,e\in\delta T}\lambda_T\ge 1\quad(e\in\delta S).
\end{equation}
\end{enumerate}
The cone $D_n$ is closed and polyhedral, and $D_n\subseteq C_n$.
\end{proposition}
\begin{IEEEproof}
If each coordinate has a supporting graph, the maximum of their cut
functions is $x$. Conversely, for each coordinate of a maximum in (ii),
take a graph realizing it. This verifies the equivalence of (i) and (ii).
Either condition gives $x\ge0$.

\emph{Duality at a fixed cut.}
For $x\ge0$ maximize the weight that can be placed on the edges of
$\delta S$ while satisfying all the cut bounds.
\begin{equation}\label{eq:primal}
 \max_{w\ge0}\ \sum_{e\in\delta S} w_e
 \qquad\text{subject to}\qquad
 \sum_{e\in\delta S\cap\delta T}w_e\le x_T\quad(T\mid T\comp\in\cuts).
\end{equation}
The zero weighting is feasible. The constraint for the target cut bounds the
objective by $x_S$. A supporting graph exists exactly when this upper
bound is attained. The dual variable for the constraint at cut
$T\mid T\comp$ is $\lambda_T$. Each edge variable yields the respective
cover constraint in \eqref{eq:cover}. Strong linear programming duality
thus identifies the maximum with the minimum cover cost
$\sum_{T\mid T\comp\in\cuts}\lambda_T x_T$. This shows (i) if and only if (iii).
Taking a separate copy of \eqref{eq:primal} with equality at each target
provides a finite homogeneous linear system in $x$ and the edge weights.
Its projection onto $x$ is $D_n$, and consequently is a closed polyhedral cone.

\emph{Realizing the maximum in $C_n$.}
Fix graphs $w^1,\ldots,w^m$ as in (ii) and let $L$ be a positive integer.
For graph $k$, place on each edge $\{i,j\}$ the bipartite tensor
$\sum_{a=1}^d e_a\otimes e_a$ with $d=\lceil 2^{Lw^k_{\{i,j\}}}\rceil$.
Take the tensor product over edges, grouping all factors belonging
to the same party. Call the resulting tensor $X_L^k$.

An edge contributes rank $d$ if it crosses $T\mid T\comp$ and rank one otherwise.
Ranks multiply under Kronecker products, and rounding up modifies each
log rank by at most one bit. Consequently
\[
 Lg_{w^k}(T)\le x_T(X_L^k)\le Lg_{w^k}(T)+\binom n2.
\]
As in the four-party construction of Cadney et al.~\cite[Sec.~IV]{CHLW},
take $X_L=\bigoplus_{k=1}^m X_L^k$ with orthogonal summands at \emph{every} site.
Each nontrivial flattening is block diagonal up to zero rows and columns,
and hence its rank is the sum of the $m$ ranks. This sum lies between the largest
rank and $m$ times that rank. Since $x_T=\max_k g_{w^k}(T)$, we derive
\[
 0\le x_T(X_L)-Lx_T\le \binom n2+\log_2 m.
\]
Hence $x(X_L)/L\to x$. By \eqref{eq:cone}, $C_n$ is closed and contains
each $x(X_L)/L$, so it contains $x$.
\end{IEEEproof}

\section{Rank Inequalities}\label{sec:validity}
\subsection{Fractional Covers of Marginal Supports}
To derive nine of the eleven rows we will distribute $x_I$ among the
sites of $I$. The goal is to identify a \emph{single} distribution that
satisfies the bound for every $J\subseteq I$ at once.

A fractional cover of $I$ gives nonnegative weights $\lambda_J$ to
nonempty subsets $J\subseteq I$, with $\sum_{J\ni i}\lambda_J\ge1$
for each $i\in I$. We set $\lambda_\varnothing=0$. If each of these
sums is one, the cover is an exact fractional partition. This time the weights cover sites, whereas \eqref{eq:cover} calls on
us to cover edges. For a star the two concepts coincide when we orient
all cuts away from its center.

For a tensor $X$, let $U_I$ be the image of its $I$-flattening, a
subspace of the tensor product on $I$. When $J\subseteq I$, contracting
the vectors in $U_I$ against all dual basis vectors on $I\setminus J$
spans $U_J$. Indeed, contracting first outside $I$ and then on
$I\setminus J$ provides all the columns of the $J$-flattening.
In particular $\dim U_J=r_J$. These spaces are Gromov's tensorial
reductions~\cite[p.~557]{Gromov}.

\begin{lemma}\label[lemma]{lem:singleton}
For $x\in C_n$ and each $I\subseteq V$ there are nonnegative $u_i$ on $I$ such that
\begin{equation}\label{eq:singleton}
 \sum_{i\in I}u_i=x_I,\qquad
 \sum_{i\in J}u_i\le x_J \quad(J\subseteq I).
\end{equation}
In particular, $x_I\le\sum_{J\subseteq I}\lambda_J x_J$ for every
nonnegative fractional cover of $I$. Every singleton target has a supporting graph.
\end{lemma}
\begin{IEEEproof}
For $I=\varnothing$ the statement is immediate. First consider $x=x(X)$.
Take product bases, order the sites of $I$, and order the basis words
lexicographically. Row reduction provides a basis of $U_I$ with distinct
leading words. Let $P$ be their set, so $|P|=r_I$.

Write $\pi_J$ for deletion of the letters outside $J$. We claim
$|\pi_J P|\le r_J$. For each distinct projected word, take one leading
word above it and the corresponding basis vector. Contract that vector
against the dual basis word singled out by its leading letters outside $J$.
All surviving words agree at the deleted positions. Their lexicographic
order is hence the order of their projections. The projected leading
word is still first, and therefore the resulting vectors in $U_J$ have distinct
leading words and are linearly independent.

We apply the chain-rule argument for fractional covers~\cite[Prop.~II]{MT}.
Let $Z$ be uniform on $P$ and $u_i$ the conditional entropy of $Z_i$ given the preceding letters.
The chain rule shows that $\sum_{i\in I}u_i=H(Z)=\log_2|P|=x_I$.
For $i\in J$, omitting earlier letters outside $J$ from the conditioning
can only increase this entropy. The chain rule on $J$ shows that
\[
 \sum_{i\in J}u_i\le H(Z_J)\le\log_2|\pi_J P|\le x_J.
\]
The vectors $x$ admitting such weights form a closed polyhedral cone,
by projecting the linear system \eqref{eq:singleton} with $u_i\ge0$.
The assertion hence extends to $C_n$ by \eqref{eq:cone}.

For any fractional cover, the nonnegativity of the $u_i$ gives
\[
 \sum_{J\subseteq I}\lambda_J x_J
 \ge\sum_{i\in I}u_i\sum_{J\ni i}\lambda_J
 \ge\sum_{i\in I}u_i=x_I.
\]
For $I=V\setminus\{a\}$, put weight $u_i$ on edge $\{a,i\}$. Orienting cuts away from $a$
yields $g_w(J)=\sum_{i\in J}u_i$ for $J\subseteq I$, so \eqref{eq:singleton} ensures support at $\{a\}$.
\end{IEEEproof}

Apply \cref{lem:singleton} to $I=\{B,C,D,E\}$. In \rowid{1}--\rowid{6},
orient each cut on the right away from $A$ and divide its coefficient
by the coefficient of $x_{\{A\}}$. This results in a fractional cover of $I$.

\begin{figure}[!t]
\centering
\begin{tikzpicture}[x=.84cm,y=.65cm,font=\small]
\foreach \sh/\row/\last/\tot in {0/3/{\{B,C\}}/1,8.5/4/{\{B,C,E\}}/{3/2}}{
  \begin{scope}[xshift=\sh cm]
    \node at (-.2,1.05) {\rowid{\row}};
    \foreach \i/\name in {1/B,2/C,3/D,4/E}{
      \node at (\i,1.05) {$\name$};
      \draw[black!18] (\i,.52)--(\i,-2.42);
    }
    \foreach \y/\set in {0/{\{C,D,E\}},-1/{\{B,D,E\}},-2/\last}{
      \node[anchor=east] at (.33,\y) {$\set$};
      \draw[black!18] (.55,\y)--(4.45,\y);
    }
    \foreach \x/\y in {2/0,3/0,4/0,1/-1,3/-1,4/-1,1/-2,2/-2}
      \fill[cutink] (\x,\y) circle[radius=2.4pt];
    \ifnum\row=4
      \fill[cutink] (4,-2) circle[radius=2.4pt];
      \draw[cutink,line width=.85pt] (4,-2) circle[radius=5pt];
    \fi
    \draw[black!70] (-1.9,-2.59)--(4.5,-2.59);
    \node[anchor=east] at (.33,-3.22) {Total};
    \foreach \i in {1,2,3} \node at (\i,-3.22) {$1$};
    \node at (4,-3.22) {$\tot$};
  \end{scope}
}
\end{tikzpicture}
\caption{The covers underlying \rowid{3} and \rowid{4}. Each dot contributes
$1/2$ to its column. The circled incidence at $E$ is the only distinction.}
\label{fig:incidence}
\end{figure}
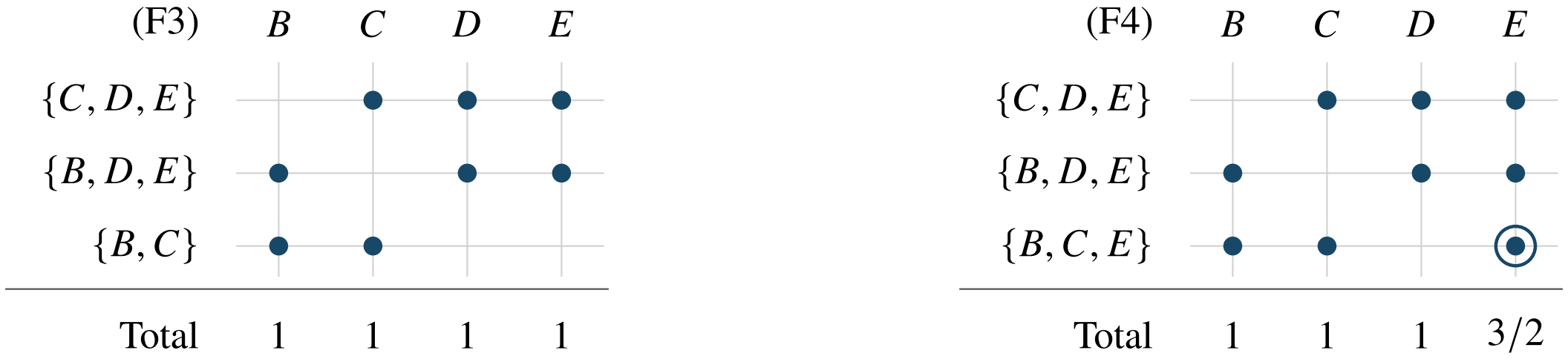

For instance, \rowid{3} gives $\{C,D,E\}$, $\{B,D,E\}$ and $\{B,C\}$ with weights $1/2$. Replacing $\{B,C\}$ by $\{B,C,E\}$ yields
\rowid{4}. This contributes half a unit of coverage at $E$, as illustrated in
\cref{fig:incidence}. All five rows other than \rowid{4} cover each
site exactly once.

For \rowid{7} and \rowid{8}, apply \cref{lem:singleton} to
$\{A,B\}=\{A\}\sqcup\{B\}$ and $\{C,D,E\}=\{C,D\}\sqcup\{E\}$, respectively. For \rowid{10}, take the
three pairs of $\{C,D,E\}$ with weights $1/2$.

\subsection{Local Filtering at the Target Pair}
The remaining two rows, \rowid{9} and \rowid{11}, bound $x_{\{A,B\}}$ by a weighted sum of log ranks
across cuts separating $A$ from $B$. We bound each term below by an
entropy of the same pure state $Z$. For $J\subseteq V$, write $H_J$ for the von Neumann entropy of the marginal on $J$.
For a pure state $Z$, the Schmidt decomposition leads to the same nonzero eigenvalues
on $J$ and $J\comp$, and hence $H_J(Z)=H_{J\comp}(Z)$. For example, $H_{\{A,B\}}(Z)=H_{\{C,D,E\}}(Z)$.
In addition, $0\le H_J(Z)\le x_J(Z)$. Strong subadditivity~\cite{LR} implies
\begin{equation}\label{eq:ssa}
 H_U+H_W\ge H_{U\cap W}+H_{U\cup W}.
\end{equation}
Cadney et al.~\cite[proofs of Thms.~1 and~2]{CHLW} filter one site before using \eqref{eq:ssa}.
Here we require $H_{\{A\}}(Z)+H_{\{B\}}(Z)\ge x_{\{A,B\}}(X)$.
A joint invertible map on $\{A,B\}$ can equalize the nonzero Schmidt coefficients
across this cut but may enlarge $r_{\{B,C\}}$. We employ separate invertible maps
at $A$ and $B$ and pass to a limit.

\begin{lemma}[Filtering at a pair]\label[lemma]{lem:filter}
For every nonzero tensor $X$ on $\{A,B,C,D,E\}$ there is a unit vector $Z$ with
\[
 r_T(Z)\le r_T(X)\quad(T\mid T\comp\in\cuts),\qquad
 H_{\{A\}}(Z)+H_{\{B\}}(Z)\ge x_{\{A,B\}}(X).
\]
\end{lemma}
\begin{IEEEproof}
Set $d=r_{\{A,B\}}(X)$. For invertible $g_A,g_B$, let $M$ be the
$\{A,B\}$-flattening of $Y=(g_A\otimes g_B\otimes\id)X$. Write $\rho$ for
the pure state of $Y/\|Y\|$ and $\Pi$ for the projector onto the image of
$M$. The state $\Pi/d$ on $\{A,B\}$ has entropy $\log_2 d$. It will suffice here
to make the one-site marginals of $\rho$ approach those of $\Pi/d$,
as we can then apply subadditivity to the latter state.

\emph{A function whose derivatives compare the marginals.}
Take
\[
 f(g_A,g_B)=\ln\|M\|_F^2-\frac1d\ln\|\textstyle\bigwedge^d M\|_F^2.
\]
Here $\|\cdot\|_F$ is the Frobenius norm. The two squared norms are
the sum and the product, respectively, of the $d$ positive squared
singular values of $M$. The arithmetic--geometric mean inequality
thus gives $f\ge\ln d$.

At a site $i\in\{A,B\}$ replace $g_i$ by $\exp(tK/2)g_i$, where $K$
is Hermitian and $\|K\|_{\rm op}\le1$. Write $\widetilde K$ for $K$
acting at $i$ tensored with the identity at the other site of $\{A,B\}$.
Along this curve the derivative of $f$ at zero is
\[
 v=\tr K\bigl(\rho_{\{i\}}-(\Pi/d)_{\{i\}}\bigr).
\]
Indeed, differentiating the first logarithm results in $\tr(K\rho_{\{i\}})$.
For the second, let the columns of $U$ be an orthonormal basis of
the image of $M$. The top nonzero exterior power has one-dimensional
image, and hence the squared exterior norm is multiplied by the squared volume
of the filtered basis, namely $\det(U^*e^{t\widetilde K}U)$.
At zero the Gram matrix is the identity. The log determinant accordingly has
derivative $\tr(U^*\widetilde K U)=\tr(\widetilde K\Pi)$, as needed.

\emph{Passing to a minimizing sequence.}
We need $v$ to tend to zero even if $f$ never attains its infimum.
In a basis diagonalizing $K$, each logarithm along the curve has the form
$\ln\sum_j a_j e^{t b_j}$ with $a_j\ge0$. For $M$, the $b_j$ are eigenvalues
of $\widetilde K$ in $[-1,1]$. For $\bigwedge^d M$, they are sums of $d$ such
eigenvalues. Each logarithm has second derivative equal to the variance of the
$b_j$ under weights proportional to $a_j e^{t b_j}$. The first variance is at
most one and the second appears with coefficient $-1/d$, which means that $f''\le1$ along
the curve. From Taylor's theorem, the change in $f$ is at most $vt+t^2/2$.
Setting $t=-v$ gives us
\[
 f(g_A,g_B)-\inf f\ \ge\ \frac{v^2}{2}.
\]
It follows that every such $v$ tends to zero along any minimizing sequence.

By compactness, choose a common subsequence on which the normalized tensors
converge to a unit vector $Z$ and the projectors converge to $\Pi_*$.
The identities $\Pi^2=\Pi=\Pi^*$ and $\tr\Pi=d$ pass to the limit.
In particular, $\Pi_*$ has rank $d$ even if the flattening of $Z$ has
smaller rank. Testing the derivatives on a Hermitian basis at each site
demonstrates that $Z$ and $\Pi_*/d$ have equal marginals on $A$ and on $B$.
Thus
\[
 H_{\{A\}}(Z)+H_{\{B\}}(Z)\ge H_{\{A,B\}}(\Pi_*/d)=\log_2 d.
\]
Each filter preserves every flattening rank because its local maps are invertible. For each $T\mid T\comp\in\cuts$,
the minors of order $r_T(X)+1$ accordingly vanish throughout the sequence
and still vanish at the limit, yielding $r_T(Z)\le r_T(X)$.
\end{IEEEproof}

The entropy bound also follows from the characterization of entanglement
polytopes in~\cite[Theorem~3.29]{CVZ}, based on~\cite{WDGC}, or from
the equality of support and quantum functionals~\cite[Theorem~I.1]{SDW}.
The proof above uses only filters at the two target sites.

\subsection{The Two Split-Cut Inequalities}
\begin{proposition}[Split cuts]\label[proposition]{prop:split}
Rows \rowid{9} and \rowid{11} hold on $C_5$.
\end{proposition}
\begin{IEEEproof}
For a nonzero tensor $X$, choose $Z$ from \cref{lem:filter}. In this proof
write $H_T=H_T(Z)$ and $x_T=x_T(X)$. We have $H_T\le x_T$ at every
cut and $H_{\{A\}}+H_{\{B\}}\ge x_{\{A,B\}}$. To establish \rowid{9}, replace $\{A,C\}$ by its
complement $\{B,D,E\}$. The two sets $\{B,D,E\}$ and $\{B,C\}$ now intersect in $\{B\}$ and
have union $\{B,C,D,E\}$. By \eqref{eq:ssa} and purity,
\[
 x_{\{A,C\}}+x_{\{B,C\}}\ge H_{\{B,D,E\}}+H_{\{B,C\}}
 \ge H_{\{B\}}+H_{\{B,C,D,E\}}=H_{\{B\}}+H_{\{A\}}\ge x_{\{A,B\}}.
\]
For \rowid{11}, apply \eqref{eq:ssa} first to $\{B,C\}$ and $\{B,D\}$ and then to
$\{B,C,D\}$ and $\{B,E\}$. Each intersection contributes a copy of $H_{\{B\}}$, establishing
\[
 H_{\{B,C\}}+H_{\{B,D\}}+H_{\{B,E\}}\ge H_{\{B\}}+H_{\{B,C,D\}}+H_{\{B,E\}}
 \ge 2H_{\{B\}}+H_{\{A\}}.
\]
Adding $H_{\{A\}}$ gives the second copy of $H_{\{A\}}+H_{\{B\}}$. Hence
\[
 x_{\{A\}}+x_{\{B,C\}}+x_{\{B,D\}}+x_{\{B,E\}}\ge 2(H_{\{A\}}+H_{\{B\}})\ge 2x_{\{A,B\}}.
\]
Both inequalities extend to $C_5$ by linearity and continuity.
\end{IEEEproof}

The fractional covers in \cref{lem:singleton} and the proofs of \rowid{9} and \rowid{11}
demonstrate all of \cref{tab:facets}.

\section{Completeness on Five Parties}\label{sec:complete}
Let $x\in\R^{15}$ satisfy all $210$ inequalities derived by permuting the party labels in the eleven rows of \cref{tab:facets}.
We will show $x\in C_5$ by building a supporting graph for each cut.

Relabeling the parties preserves this system. By symmetry, it suffices to build a weighted star for $\{A\}$ and a weighted complete bipartite graph $K_{2,3}$ for $\{A,B\}$.
To cover all five singleton cuts and ten pair cuts, relabel $x$ first and undo the relabeling on the graph.

We first draw three consequences of \cref{tab:facets}. The star construction draws on all three. In \cref{sec:pair} we also apply the \hyperref[item:singleton-bounds]{singleton bounds} to split the weight of a pair.
\par
\begin{enumerate}[label=\arabic*.,ref=\arabic*,nosep,itemsep=.25\baselineskip]
\item\label{item:nonnegativity} \textbf{Nonnegativity.} For every subsystem $S\subseteq V$,
\begin{equation*}
 x_S\ge 0.
\end{equation*}

\begin{IEEEproof}
For distinct $i,j\in V$, \rowid{1} and \rowid{7} imply the three triangle inequalities
for $x_{\{i\}},x_{\{j\}},x_{\{i,j\}}$. Adding the two with a given coordinate on
the right confirms that twice that coordinate is nonnegative. This covers every
nontrivial cut, and $x_\varnothing=x_V=0$.
\end{IEEEproof}

\item\label{item:subadditivity} \textbf{Subadditivity.} For disjoint subsets $J,K\subseteq V$,
\begin{equation*}
 x_{J\sqcup K}\le x_J+x_K.
\end{equation*}

\begin{IEEEproof}
If $J$ or $K$ is empty, equality holds. If $J\sqcup K=V$, the bound is immediate from
\hyperref[item:nonnegativity]{nonnegativity}. Otherwise the three nonempty blocks
$J,K,(J\sqcup K)\comp$ have sizes $1,1,3$ or $1,2,2$ in some order.
Using $x_{J\sqcup K}=x_{(J\sqcup K)\comp}$, the first case results in \rowid{1}
or \rowid{7} and the second gives \rowid{2} or \rowid{8}.
\end{IEEEproof}

\item\label{item:singleton-bounds} \textbf{Singleton bounds.} For distinct parties $i,j,k\in V$,
\begin{equation}\label{eq:cell}
\begin{aligned}
 x_{\{i\}}&\le x_{\{i,j\}}+x_{\{i,k\}},\\
 x_{\{i\}}&\le x_{\{i,j\}}+x_{\{j,k\}}.
\end{aligned}
\end{equation}
\begin{IEEEproof}
For the first bound we adopt the approach of Song et al.~\cite[eqs.~(80)--(82)]{SCSH}.
From \rowid{3}, $2x_{\{i\}}$ is at most the sum of the three pair coordinates
on $\{i,j,k\}$. Apply \rowid{9} to replace $x_{\{j,k\}}$ by the sum of the other
two coordinates, then divide by two. Replacing $x_{\{i,k\}}$ instead proves the second bound.
\end{IEEEproof}
\end{enumerate}

\subsection{Stars for Singleton Cuts}
To build a supporting graph at $\{A\}$, it suffices to consider a star centered at $A$,
as only the four edges incident to $A$ contribute to the target cut. Represent each cut
by its side $J\subseteq I=\{B,C,D,E\}$ excluding $A$. The cut separates the endpoints of $\{A,i\}$
exactly when $i\in J$. As a result, a fractional cover of the four edges is exactly a fractional cover of the four parties in $I$.

\begin{lemma}\label[lemma]{lem:star}
The inequalities of \cref{tab:facets} show the existence of a supporting
graph at $\{A\}$.
\end{lemma}
\begin{IEEEproof}
From \cref{prop:duality}, it suffices to show
that the minimum in
\[
 \min_{\lambda\ge0}\ \sum_{\varnothing\ne J\subseteq I}\lambda_J x_J
 \qquad\text{subject to}\qquad
 \sum_{J\ni i}\lambda_J\ge1\quad(i\in I)
\]
is at least $x_{\{A\}}$. The full set $I$ with weight one already attains
cost $x_I=x_{\{A\}}$. Among minimum-cost covers, minimize the total weight
$W=\sum_J\lambda_J$, and take a vertex of the resulting optimal face.
By nonnegativity (item~\ref{item:nonnegativity}), every cover costs at least zero.
As $W\ge0$ and the polyhedron is pointed, the optimal face has a vertex.

\emph{Reducing the support.}
Call a set positive if its weight is positive. Two disjoint positive
sets $J,K$ would let us move $\min\{\lambda_J,\lambda_K\}$ from each
to $J\sqcup K$, adding this amount just once. Every site's coverage
would stay the same. Subadditivity (item~\ref{item:subadditivity}) gives us
$x_{J\sqcup K}\le x_J+x_K$, so the cost would not increase,
while $W$ would decrease. Consequently the positive sets intersect pairwise.

A site is \emph{tight} if its coverage is exactly one. On the tight sites,
the incidence columns of the positive sets are linearly independent.
Otherwise, small perturbations along a dependence in either direction
would retain positivity and all cover constraints, which contradicts
extremality. Hence the number $m$ of positive sets is at most four.
Independence rules out zero columns, so each positive set meets a tight
site and has weight at most one.

We have $W\ge1$, with equality only for the full set alone, since then
every site must belong to every positive set. If $I$ has weight
$0<\lambda_I<1$, subtracting that weight and dividing the remaining
weights by $1-\lambda_I$ results in another cover. Our vertex would be a
proper convex combination of this cover and the full set alone.
Weight one on $I$ rules out any other positive set, as it would meet
no tight site. The site of a positive singleton would have to be tight and, by
pairwise intersection, contained in every positive set. This too would
entail $W=1$. We may thus assume $W>1$ and that every positive
set is a pair or a triple.

\emph{A site in just one positive set.}
That set has weight one. A site it shares with another positive set
is slack. The remaining columns must hence be independent on the
tight sites outside this set, of which there are at most two. If there
is one remaining column, its weight is one. If there are two, their
incidence matrix on the two tight outside sites is invertible. Neither
row can be $(1,1)$, as the other row would then force one weight
to vanish. Consequently the matrix is a permutation matrix and both weights
are one.

In this integral case every positive set has a private site, namely
any tight site it contains. Three such sets leave just one site for
all intersections, so they are the three edges of a star. With center
$B$, \rowid{2} and \rowid{9} establish
\[
 x_{\{A\}}\le x_{\{B,C\}}+x_{\{D,E\}}\le x_{\{B,C\}}+x_{\{B,D\}}+x_{\{B,E\}}.
\]
Two intersecting pairs cannot cover $I$, so two sets must be two
triples or a triple and a pair. For triples omitting $i$ and $j$,
the first singleton bound in \eqref{eq:cell} gives us $x_{\{A\}}\le x_{\{A,i\}}+x_{\{A,j\}}$.
For a triple omitting $i$, the accompanying pair must contain $i$, so the second bound yields
$x_{\{A\}}\le x_{\{A,i\}}+x_{\{i,j\}}$.

\emph{Three sets, with every site in at least two.}
At least three sets are required because the full set is absent.
When $m=3$, no tight site belongs to all three sets, given that $W>1$.
The tight rows must therefore be drawn from
$(1,1,0),(1,0,1),(0,1,1)$. Independence demands all three, and hence the
weights are $1/2$ each. There are at least eight incidences and at
most nine. With eight we have two triples and the pair of sites
they leave out. With nine we have three triples. Taking complements of
the triples in $V$, the cost bounds are exactly \rowid{3} and
\rowid{4}, respectively.

\emph{Four sets.}
All four sites are tight. Complement each positive set in $I$ and
replace its weight $\lambda_J$ by $\mu_{I\setminus J}=\lambda_J/(W-1)$.
Before rescaling, each site occurs with weight $W-1$, so we get
an exact cover by singletons and pairs.

The complemented incidence matrix is still invertible. To prove this,
let $M$ be the original matrix, so $M\lambda=\mathbf1$. If $v$ is
in the kernel of the complemented matrix, then
$Mv=(\sum_j v_j)\mathbf1$. Invertibility of $M$ shows that
$v=(\sum_j v_j)\lambda$. Summing the entries results in
$\sum_j v_j=W\sum_j v_j$, whence $v=0$ since $W>1$.

Treat each pair as an edge and each singleton as a loop counted once.
After sorting the rows and columns by connected component, invertibility
requires each component to have as many columns as vertices. A vertex
in only one column forces its weight to be one. Exact coverage and
positivity then forbid other columns at either endpoint. An isolated
ordinary edge has too few columns, so this component is a single loop.
In any remaining component each vertex occurs at least twice and each
column contains at most two vertices. Equality of the counts forces
every vertex to occur twice and every column to be an ordinary edge.
The component is a cycle. It must be odd, as alternating signs on
an even cycle result in a column dependence.

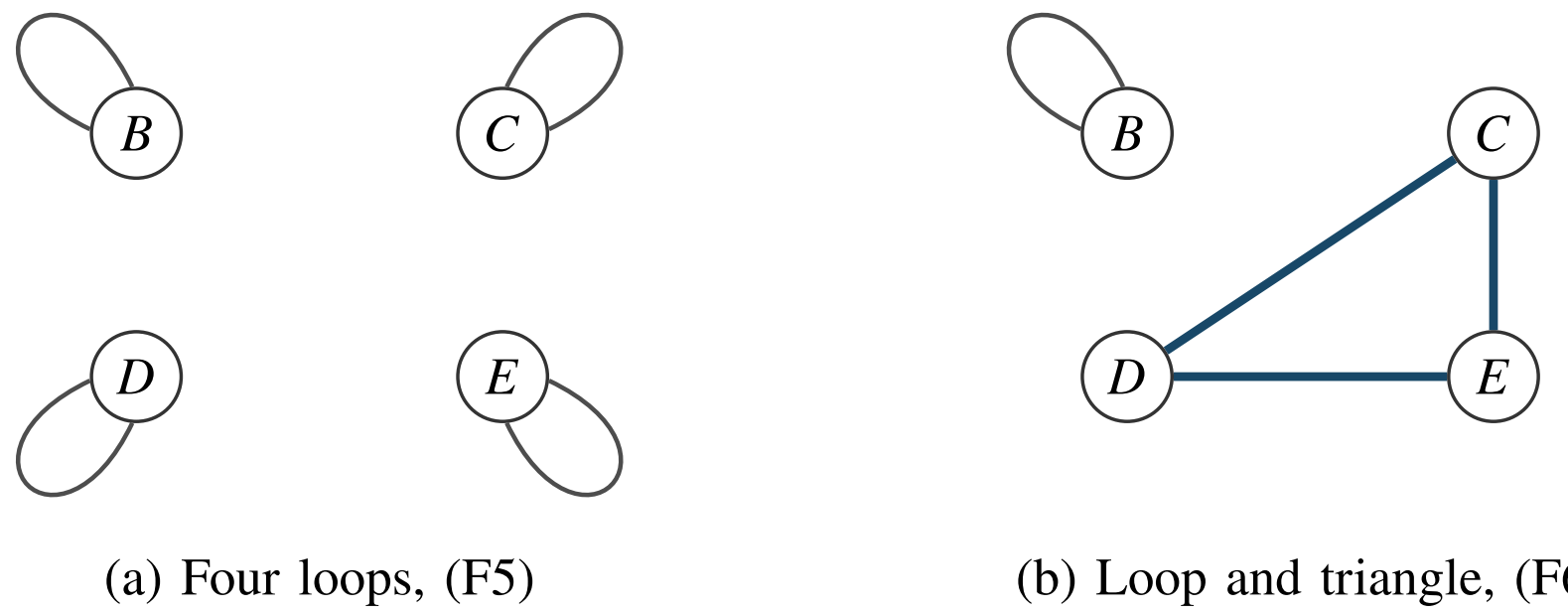
\begin{figure}[!t]
\centering
\begin{tikzpicture}[x=1cm,y=1cm]
\foreach \panel/\shift in {1/0,2/6.6}{
 \begin{scope}[xshift=\shift cm]
  \foreach \v/\x/\y in {B/-1.22/.81,C/1.22/.81,D/-1.22/-.81,E/1.22/-.81}
   \node[site] (\v) at (\x,\y) {$\v$};
  \draw[link] (B.175) .. controls +(-1,.48) and +(-.48,1) .. (B.95);
  \ifnum\panel=1
   \draw[link] (C.5) .. controls +(1,.48) and +(.48,1) .. (C.85);
   \draw[link] (D.185) .. controls +(-1,-.48) and +(-.48,-1) .. (D.265);
   \draw[link] (E.355) .. controls +(1,-.48) and +(.48,-1) .. (E.275);
   \node[figtext] at (0,-2.18) {(a) Four loops, \rowid{5}};
  \else
   \draw[crossed] (C)--(D) (D)--(E) (E)--(C);
   \node[figtext] at (0,-2.18) {(b) Loop and triangle, \rowid{6}};
  \fi
 \end{scope}
}
\end{tikzpicture}
\caption{Exact covers after complementing the four sets in $\{B,C,D,E\}$.
A loop contributes one at its site. Each edge of the triangle
contributes $1/2$ at each endpoint.}
\label{fig:loops}
\end{figure}

Only the two patterns in \cref{fig:loops} fit on four sites.
To find the original weights, divide the new ones by
$\sum_J\mu_J-1=1/(W-1)$ and complement again. Four loops give four
triples of weight $1/3$. A loop at $B$ and a triangle on $\{C,D,E\}$ yield
the triple $\{C,D,E\}$ of weight $2/3$ and the pairs $\{B,C\}$, $\{B,D\}$ and $\{B,E\}$ of weight
$1/3$ each. The desired bounds are \rowid{5} and \rowid{6}.
Consequently the chosen vertex has cost at least $x_{\{A\}}$, as needed.
\end{IEEEproof}

\subsection{Bipartite Graphs for Pair Cuts}\label{sec:pair}
\emph{The candidate graph.}
Our aim is to build a supporting graph for the cut $\{A,B\}\mid\{C,D,E\}$. Write $I=\{C,D,E\}$. As demonstrated in \cref{sec:graph},
dropping edges that do not cross the target cut preserves its weight and cannot increase the weight of any other cut. We may accordingly
restrict attention to the six edges of $K_{2,3}$ in \cref{fig:targets}(b). For each $i\in I$, the two edge weights at $i$ are determined by their sum $y_i$ and their difference $\Delta_i=w_{\{A,i\}}-w_{\{B,i\}}$.

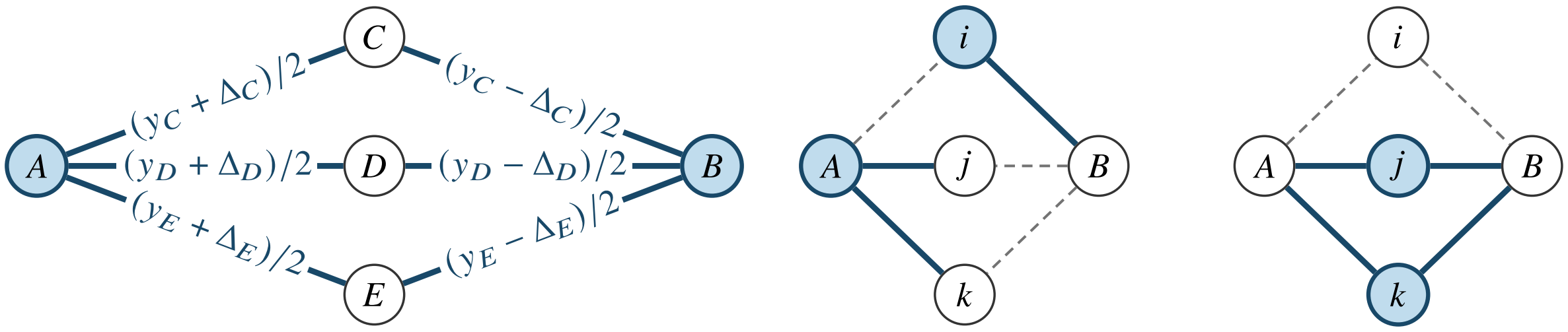
\begin{figure}[!ht]
\centering
\begin{tikzpicture}[x=1cm,y=1cm,
  weight/.style={sloped,fill=white,inner sep=1.4pt,font=\small,text=cutink}]
\begin{scope}
 \node[target] (A) at (-3.38,0) {$A$};
 \node[target] (B) at (3.38,0) {$B$};
 \foreach \v/\h in {C/1.29,D/0,E/-1.29}{
  \node[site] (\v) at (0,\h) {$\v$};
  \draw[crossed] (A) -- node[weight,pos=.54] {$(y_{\v}+\Delta_{\v})/2$} (\v);
  \draw[crossed] (\v) -- node[weight,pos=.46] {$(y_{\v}-\Delta_{\v})/2$} (B);
 }
 \node[figtext] at (0,-2.02) {(a) Candidate weights};
\end{scope}
\begin{scope}[xshift=5.91cm]
 \node[target] (a) at (-1.34,0) {$A$};
 \node[site] (b) at (1.34,0) {$B$};
 \node[target] (i) at (0,1.29) {$i$};
 \node[site] (j) at (0,0) {$j$};
 \node[site] (k) at (0,-1.29) {$k$};
 \draw[uncut] (a)--(i) (b)--(j) (b)--(k);
 \draw[crossed] (a)--(j) (a)--(k) (b)--(i);
 \node[figtext] at (0,-2.02) {(b) $g_w(\{A,i\})=a-\Delta_i$};
\end{scope}
\begin{scope}[xshift=10.25cm]
 \node[site] (a) at (-1.34,0) {$A$};
 \node[site] (b) at (1.34,0) {$B$};
 \node[site] (i) at (0,1.29) {$i$};
 \node[target] (j) at (0,0) {$j$};
 \node[target] (k) at (0,-1.29) {$k$};
 \draw[uncut] (a)--(i)--(b);
 \draw[crossed] (a)--(j)--(b) (a)--(k)--(b);
 \node[figtext] at (0,-2.02) {(c) $g_w(\{j,k\})=z-y_i$};
\end{scope}
\end{tikzpicture}
\caption{The candidate graph and two sample cuts. Solid edges cross the cut marked by the shaded vertices.
Here $a$ is the degree of $A$, $z$ is the total weight, and $i,j,k$ are distinct elements of $I$.}
\label{fig:paircuts}
\end{figure}

\emph{Conditions for support.}
All six edges cross $\{A,B\}\mid\{C,D,E\}$, so their weights must sum to
$z=x_{\{A,B\}}$. In \cref{fig:paircuts}(a), the degrees $a,b$ at $A,B$ sum to the
total weight and differ by $\sum_i\Delta_i$. Requiring nonnegative weights as well leads to
\begin{subequations}\label{eq:notation}
\begin{equation}\label{eq:pair-balance}
 a+b=\sum_{i\in I}y_i=z,\qquad \sum_{i\in I}\Delta_i=a-b,\qquad
 |\Delta_i|\le y_i\quad(i\in I).
\end{equation}
Throughout this subsection, $i,j,k$ denote distinct elements of $I$. The other fourteen cut bounds are
\begin{equation}\label{eq:pair-bounds}
\begin{alignedat}{3}
 a&\le\alpha=x_{\{A\}},\qquad & b&\le\beta=x_{\{B\}},\qquad & y_i&\le s_i=x_{\{i\}},\\
 a-\Delta_i&\le p_i=x_{\{A,i\}},& b+\Delta_i&\le q_i=x_{\{B,i\}},& z-y_i&\le t_i=x_{\{j,k\}}.
\end{alignedat}
\end{equation}
\end{subequations}
The first line bounds the five degrees. For the nine pairs, adding $i$ to $\{A\}$
replaces edge $\{A,i\}$ by $\{B,i\}$ in the cut, a change of $-\Delta_i$.
At $B$ the change is $+\Delta_i$. The cut at $\{j,k\}$ leaves out just the edges at $i$.

Conversely, \eqref{eq:pair-balance} makes the six weights nonnegative and sets both the sum and the difference of the degrees at $A,B$.
The degrees are thus $a,b$. From \cref{sec:graph}, the conditions in \eqref{eq:notation} are necessary and sufficient for support.

We now build a graph satisfying \eqref{eq:pair-balance} and \eqref{eq:pair-bounds} in three steps. We choose $a,b$ in \cref{lem:ab}, the $y_i$ in \cref{lem:y} and the $\Delta_i$ in \cref{prop:pair}.

\emph{Step 1. Choosing the degrees at $A$ and $B$.}
Write $P=\sum_i p_i$, $Q=\sum_i q_i$ and $T=\sum_i t_i$.
Summing $a-\Delta_i\le p_i$ in \eqref{eq:pair-bounds} and applying \eqref{eq:pair-balance}
gives $3a-(a-b)=z+a\le P$. Likewise $b\le Q-z$. Since $a\le\alpha$,
\[
 z=a+b\le\alpha+Q-z,\qquad\text{or equivalently}\qquad
 2x_{\{A,B\}}\le x_{\{A\}}+x_{\{B,C\}}+x_{\{B,D\}}+x_{\{B,E\}}.
\]
Accordingly, \rowid{11} is a necessary condition for the existence of a supporting graph at $\{A,B\}$.
The vector $x$ satisfies this condition by assumption.

The cuts on the three-site side further constrain the split. Since $y_j\ge z-t_j$ and $y_k\ge z-t_k$,
\[
 a-p_i\le\Delta_i\le y_i=z-y_j-y_k\le t_j+t_k-z.
\]
It follows that $a\le p_i+t_j+t_k-z$. Interchanging $A,B$ yields the corresponding bound on $b$.

\begin{lemma}[Splitting the target]\label[lemma]{lem:ab}
There exist $a,b\ge0$ with $a+b=z$ such that
\begin{align}
 a&\le\min\{\alpha,P-z,\min_i(p_i+t_j+t_k-z)\},\label{eq:capA}\\
 b&\le\min\{\beta,Q-z,\min_i(q_i+t_j+t_k-z)\}.\label{eq:capB}
\end{align}
In each minimum, $j,k$ are the two indices other than $i$.
\end{lemma}
\begin{IEEEproof}
The following bounds from \cref{tab:facets} also hold with $A,B$ swapped.
\begin{align}
 z&\le s_i+t_i,\quad z\le p_i+q_i,\quad 2z\le T,\quad
 t_i\le t_j+t_k,\quad z\le t_j+t_k, \label{eq:basic1}\\
 t_k&\le p_i+p_j,\quad q_i\le q_j+t_k,\quad
 2\alpha\le p_i+p_j+t_k,\quad
 \alpha\le p_i+p_j,\quad \alpha\le p_i+t_j. \label{eq:basic2}
\end{align}
For \eqref{eq:basic1}, apply \rowid{8}--\rowid{10}. In particular,
$2z\le T=t_i+t_j+t_k\le2(t_j+t_k)$ proves the last bound.
In \eqref{eq:basic2}, $t_k=x_{\{i,j\}}$. The first two bounds result from
\rowid{9}, the third from \rowid{3} and the last two from \eqref{eq:cell}.
Applying \rowid{10} to $\{B,i\}$ with complement $\{A,j,k\}$ shows that
\[
 2q_i\le p_j+p_k+t_i\le 2(p_j+p_k).
\]
Thus $z\le p_i+q_i\le P$, and by symmetry $z\le Q$.
Since \eqref{eq:basic1} yields $z\le t_j+t_k$ and all coordinates are nonnegative
(item~\ref{item:nonnegativity}), every upper bound in \eqref{eq:capA}--\eqref{eq:capB} is nonnegative.

Set $P_i=p_i+t_j+t_k$ and $Q_i=q_i+t_j+t_k$. The split exists exactly when
the minima in \eqref{eq:capA} and \eqref{eq:capB} sum to at least $z$.
Pairing each bound on $a$ with each bound on $b$ results in seven cases up to exchanging $A,B$.
\begin{align*}
 \alpha+\beta&\ge z &&\text{by \rowid{7}},\\
 \alpha+Q&\ge 2z &&\text{by \rowid{11}},\\
 \alpha+Q_i&\ge T\ge 2z &&\text{since } t_i\le\alpha+q_i,\\
 P+Q&\ge 3z &&\text{by summing }p_i+q_i\ge z,\\
 P+Q_i&\ge z+T\ge 3z &&\text{since }p_j+p_k\ge t_i,\\
 P_i+Q_i&\ge z+2(t_j+t_k)\ge3z,\\
 P_i+Q_j&=T+p_i+q_j+t_k\ge T+p_i+q_i\ge3z.
\end{align*}
The third comparison uses $t_i\le\alpha+q_i$ from \rowid{8}.
In the last one, $q_j+t_k\ge q_i$ by \eqref{eq:basic2}.
Take $a$ to be the lesser of $z$ and the right-hand side of
\eqref{eq:capA}. Consequently $b=z-a$ satisfies \eqref{eq:capB}.
\end{IEEEproof}

\emph{Step 2. Choosing the degrees at $C,D,E$.}
From \eqref{eq:pair-bounds}, $z-t_i\le y_i\le s_i$.
Since $w_{\{A,i\}}\le\min\{a,y_i\}$, we need
$|a-y_i|\le a+y_i-2w_{\{A,i\}}=g_w(\{A,i\})\le p_i$.
In the same way $|b-y_i|\le q_i$. Combined with $y_i\ge0$, these give the intervals below.

In this step and in Step~3 we work with interpolation. For nonempty intervals $[L_i,U_i]$, the sum of the
choices $(1-t)L_i+tU_i$ fills $[\sum_i L_i,\sum_i U_i]$ as $t$ ranges from zero to one.

\begin{lemma}[Degrees on the three-site side]\label[lemma]{lem:y}
For any $a,b$ as in \cref{lem:ab}, there are $y_i$ summing to $z$ in the intervals
\begin{equation}\label{eq:interval}
 L_i=\max\{0,z-t_i,a-p_i,b-q_i\}
 \ \le y_i\le\
 U_i=\min\{s_i,a+p_i,b+q_i\}.
\end{equation}
\end{lemma}
\begin{IEEEproof}
We verify nonemptiness and show that the endpoint sums bracket $z$.

\emph{Nonempty intervals.}
For the upper bound $s_i$, apply $z\le s_i+t_i$ from
\eqref{eq:basic1} and $a\le\alpha\le s_i+p_i$ from \eqref{eq:capA}
and \rowid{1}, together with the corresponding bound for $b$.
For the upper bound $a+p_i$, the two comparisons that call for confirmation are
\[
 z-t_i\le a+p_i\quad\text{and}\quad b-q_i\le a+p_i .
\]
The first results from $b\le\beta\le t_i+p_i$ by \rowid{2}, and the
second from $b\le z\le p_i+q_i$. Exchanging $A,B$ takes care of $b+q_i$.

\emph{Upper endpoints.}
The sum of the three minima $U_i$ is the smallest sum formed by
choosing one upper bound at each site. If both $a$ and $b$ occur in a
choice, the sum is at least $a+b=z$. Otherwise, up to symmetry, there
are four cases according to how often $a$ occurs.
\begin{align*}
 s_i+s_j+s_k&\ge s_i+t_i\ge z,\\
 a+p_i+s_j+s_k&\ge a+p_i+t_i\ge a+\beta\ge z,\\
 2a+p_i+p_j+s_k&\ge t_k+s_k\ge z,\qquad
 3a+P\ge z .
\end{align*}
Here $s_j+s_k\ge t_i$ by \rowid{7}, $p_i+t_i\ge\beta$ by \rowid{2},
and $t_k\le p_i+p_j$ and $P\ge z$ were shown above.

\emph{Lower endpoints.}
Analogously, $\sum_i L_i$ is the largest sum obtained by choosing at each
site one of $0$ and the three expressions
\[
 R_i=z-t_i,\qquad M_i=a-p_i,\qquad N_i=b-q_i .
\]
Each expression is at most $z$, which handles choices with at least
two zeros. With one zero, the following bounds suffice up to symmetry.
\[
 R_i+R_j\le z,\qquad R_i+M_j\le z,\qquad
 M_i+M_j\le a,\qquad M_i+N_j\le z.
\]
Indeed, the first three rely on $t_i+t_j\ge z$, $t_i+p_j\ge\alpha\ge a$
and $p_i+p_j\ge\alpha\ge a$ from \eqref{eq:basic1}--\eqref{eq:basic2}.
The fourth uses $a+b=z$.

When no zero is chosen, there are six cases up to permutations of $i,j,k$
and exchange of $A,B$. Recall that $P_i=p_i+t_j+t_k$.
\begin{align*}
 R_i+R_j+R_k&=3z-T\le z,\\
 M_i+R_j+R_k&=a+2z-P_i\le z,\\
 M_i+M_j+R_k&=2a+z-p_i-p_j-t_k\le z,\\
 M_i+N_j+R_k&=2z-p_i-q_j-t_k\le z,\\
 M_i+M_j+M_k&=3a-P\le 2a-z\le z,\\
 M_i+M_j+N_k&\le a+b=z .
\end{align*}
The first bound rests on $T\ge2z$. The second and fifth use \eqref{eq:capA},
in the forms $a\le P_i-z$ and $a\le P-z$. The third makes use of
$2a\le2\alpha\le p_i+p_j+t_k$. For the fourth, $q_j+t_k\ge q_i$
and $p_i+q_i\ge z$. The last is immediate from $M_i+M_j\le a$ and
$N_k\le b$. Hence $\sum_i L_i\le z\le\sum_i U_i$, and the intervals
in \eqref{eq:interval} admit the desired choice.
\end{IEEEproof}

\emph{Step 3. Choosing the six edge weights.}
\begin{proposition}\label[proposition]{prop:pair}
The graph in \cref{fig:paircuts}(a) can be weighted to support $x$ at $\{A,B\}$.
\end{proposition}
\begin{IEEEproof}
Choose the degrees from \cref{lem:ab,lem:y}. The remaining conditions in
\eqref{eq:pair-balance} and \eqref{eq:pair-bounds} are exactly
\[
 \max\{-y_i,a-p_i\}\le\Delta_i\le\min\{y_i,q_i-b\},
 \qquad \sum_i \Delta_i=a-b.
\]
These intervals are nonempty. Indeed, $y_i\ge0$,
$y_i\ge a-p_i$ and $y_i\ge b-q_i$ by \eqref{eq:interval}, and
$a-p_i\le q_i-b$ since $a+b=z\le p_i+q_i$.

For the sum of the lower endpoints, choose $a-p_i$ at exactly $m$
sites and $-y_i$ elsewhere. Every possible choice is covered by one
of the following four bounds after relabeling.
\[
\begin{array}{c@{\qquad}l@{\quad}l}
 m & \text{sum} & \text{reason it is at most }2a-z=a-b\\
 \midrule
 0 & -z & a\ge0\\
 1 & a-p_i-z+y_i & y_i\le a+p_i\\
 2 & 2a-p_i-p_j-y_k & y_k\ge z-t_k,\quad t_k\le p_i+p_j\\
 3 & 3a-P & a\le P-z .
\end{array}
\]
Exchanging $A,B$ leaves the chosen $y_i$ feasible and turns each lower
endpoint into the negative of the original upper endpoint. The upper
endpoints hence sum to at least $a-b$. Interpolating as in Step~2 yields
$\Delta_i$ with the desired sum.

We can now set the weights in \cref{fig:paircuts}(a),
\[
 w_{\{A,i\}}=\frac{y_i+\Delta_i}{2},\qquad
 w_{\{B,i\}}=\frac{y_i-\Delta_i}{2}\qquad(i\in I).
\]
From \eqref{eq:pair-balance} these weights are nonnegative. Their sums at $A$ and $B$ are
$(z+(a-b))/2=a$ and $(z-(a-b))/2=b$, so $g_w(\{A,B\})=a+b=z$.
The degrees satisfy $a\le\alpha$, $b\le\beta$ and $y_i\le s_i$.
By \eqref{eq:interval}, $z-y_i\le t_i$, and the choice of $\Delta_i$ shows that
$a-\Delta_i\le p_i$ and $b+\Delta_i\le q_i$. This validates all fourteen
bounds in \eqref{eq:pair-bounds}. If $z=0$, all six weights vanish.
\end{IEEEproof}

From \cref{sec:validity}, every $x\in C_5$ satisfies all relabelings of
\cref{tab:facets}. Conversely, applying \cref{lem:star,prop:pair} to all
relabelings puts every solution in $D_5$, and \cref{prop:duality} yields
$D_5\subseteq C_5$. This confirms the half-space description in
\cref{thm:main-facets} and implies $C_5=D_5$. Now \cref{prop:duality}(ii)
yields \cref{thm:main-graphs}.

\section{Facets and Separation}\label{sec:facets}
In \cref{sec:complete} we proved that the inequalities in \cref{thm:main-facets}
characterize $C_5$ and proved \cref{thm:main-graphs}. We now prove full dimensionality,
as stated in \cref{thm:main-dimension}, and finish \cref{thm:main-facets} by
counting the facets and proving irredundancy.

\subsection{Full Dimensionality and Irredundancy}\label{sec:irredundancy}
\begin{table}[t]
\centering
\caption{An integer point in the relative interior of one facet per orbit.
Each column is indexed by the smaller side of a cut.
These are points of $C_5$.}
\label{tab:witness}
\medskip
\setlength{\tabcolsep}{1pt}\begin{tabular*}{\linewidth}{@{\extracolsep{\fill}}l*{15}{c}@{}}
\toprule
 & $\{A\}$ & $\{B\}$ & $\{C\}$ & $\{D\}$ & $\{E\}$ & $\{A,B\}$ & $\{A,C\}$ & $\{A,D\}$ & $\{A,E\}$ & $\{B,C\}$ & $\{B,D\}$ & $\{B,E\}$ & $\{C,D\}$ & $\{C,E\}$ & $\{D,E\}$\\
\midrule
\rowid{1} & 2 & 2 & 2 & 2 & 1 & 2 & 2 & 2 & 1 & 2 & 2 & 2 & 2 & 2 & 2\\
\rowid{2} & 2 & 2 & 2 & 2 & 2 & 2 & 2 & 2 & 2 & 1 & 2 & 2 & 2 & 2 & 1\\
\rowid{3} & 3 & 2 & 2 & 2 & 2 & 2 & 2 & 3 & 3 & 2 & 3 & 3 & 3 & 3 & 2\\
\rowid{4} & 3 & 2 & 2 & 2 & 3 & 2 & 2 & 2 & 4 & 3 & 3 & 3 & 3 & 3 & 3\\
\rowid{5} & 4 & 2 & 2 & 2 & 2 & 3 & 3 & 3 & 3 & 3 & 3 & 3 & 3 & 3 & 3\\
\rowid{6} & 5 & 3 & 3 & 3 & 3 & 3 & 5 & 5 & 5 & 3 & 3 & 3 & 5 & 5 & 5\\
\rowid{7} & 1 & 1 & 2 & 2 & 2 & 2 & 2 & 2 & 2 & 2 & 2 & 2 & 2 & 2 & 2\\
\rowid{8} & 2 & 2 & 2 & 2 & 1 & 2 & 2 & 2 & 2 & 2 & 2 & 2 & 1 & 2 & 2\\
\rowid{9} & 3 & 3 & 2 & 2 & 2 & 4 & 2 & 3 & 3 & 2 & 3 & 3 & 3 & 3 & 3\\
\rowid{10} & 2 & 2 & 2 & 2 & 2 & 3 & 2 & 2 & 2 & 2 & 2 & 2 & 2 & 2 & 2\\
\rowid{11} & 3 & 4 & 3 & 3 & 3 & 6 & 4 & 4 & 4 & 3 & 3 & 3 & 5 & 5 & 5\\
\bottomrule
\end{tabular*}
\end{table}

\begingroup\color{proofink}
The all-ones vector satisfies every row strictly, so it is an interior
point of $C_5$. This proves \cref{thm:main-dimension}.

With the singleton target fixed, the first six rows of
\cref{tab:facets} have $4,3,6,4,1,4$ distinct labelings, respectively.
For instance, \rowid{2} partitions four sites into two pairs, whereas
\rowid{3} singles out two of those sites. With a pair target fixed, the last
five rows have $1,3,3,1,2$ labelings. In \rowid{11} either endpoint
can supply the singleton. The eleven patterns are distinct under
permutations. With five singleton and ten pair targets, this gives
$110+100=210$ distinct inequalities.

Let $v_j$ be row $j$ of \cref{tab:witness}. We show that at $v_j$ the stated
representative of \rowid{$j$} holds with equality and all other inequalities are strict.
To assess triangle and star sums, we use $x_{\{U,W\}}$ as the weight of edge
$\{U,W\}$. This choice is independent of the supporting graphs.

Every row with left side $k x_S$ has at least $k+1$ terms on the
right, counting multiplicity. As all entries are positive, a
target of minimum value gives strict inequality.

\emph{The four witnesses $v_1,v_2,v_7,v_8$.}
Only the two coordinates on the right of the indicated inequality
are one. All other coordinates are two. A two-term bound can be tight
only for those two cuts, whose symmetric difference determines the
target up to complementation. The edges of weight one form a matching.
Every triangle or star thus involves at most one such edge.
A three-edge sum is at least five, and the four-edge sum in \rowid{5}
is at least seven. Even if the light edge is counted twice in
\rowid{6}, the sum is at least eight. The four distinct terms in
\rowid{11} sum to at least six. All these bounds are strict.

\emph{The witnesses $v_3,v_4,v_9,v_{10}$.}
The minimum is two. At a target of value three, a two-term bound
is strict, as are \rowid{6} and \rowid{11} by term count.
The four edges at any singleton of value three sum to at least ten,
ruling out equality in \rowid{5}. Thus equality demands a triangle
or a three-edge star consisting solely of edges of weight two.
We list these edges and the resulting equalities in the table.
\[
\begin{array}{c@{\quad}l@{\qquad}l}
 &\text{Edges of weight two}&\text{Equality at a target of value three}\\
 \midrule
 v_3 & \{A,B\},\{A,C\},\{B,C\},\{D,E\} & \text{triangle }\{A,B,C\}\text{ at }\{A\}\\
 v_4 & \{A,B\},\{A,C\},\{A,D\} & \text{star centered at }A\\
 v_9 & \{A,C\},\{B,C\} & \text{none}\\
 v_{10} & \text{all except }\{A,B\} & \text{triangle }\{C,D,E\}\text{ at }\{A,B\}
\end{array}
\]
In the bottom line $\{A,B\}$ is the only target of value three. The only
targets of value four are $\{A,E\}$ in $v_4$ and $\{A,B\}$ in $v_9$. In both
cases the complementary triangle has weight nine and both orientations
of \rowid{11} have right side at least nine. A two-term bound could
reach four only with two terms of value two. For $\{A,E\}$ in $v_4$
there is no such choice in \rowid{7}--\rowid{9}. For $\{A,B\}$ in $v_9$
the only way to attain four is $x_{\{A,C\}}+x_{\{B,C\}}$, as intended.

\emph{The witness $v_5$.}
Every edge has weight three. The four edges at $A$ give
$3x_{\{A\}}=12$ in \rowid{5}. At $\{A\}$ the two-term sums are at least five,
the three-edge sums are nine and the sum in \rowid{6} is fifteen.
Other singletons have minimum value. For pairs, the two-term sums are
at least four, the complementary triangle has weight nine and
\rowid{11} has right side at least eleven.

\emph{The witnesses $v_6,v_{11}$.}
The minimum is three. In both witnesses every triangle has weight
at least eleven. Indeed, all edges of weight three meet $B$, and a
triangle with two of them has third edge of weight five. Thus pair
targets of value at most five lead to strict inequalities in all five
rows. The only singleton of value four is $\{B\}$ in $v_{11}$. Its four
incident edges sum to fifteen, and the other bounds are strict by
term count.

At $A$ in $v_6$, one incident edge has weight three and the other
three have weight five. The two-term bounds exceed five, every triangle
and every three-edge star at $A$ exceeds ten, and the four incident
edges sum to eighteen. Equality in \rowid{6} requires all five terms
to have weight three, forcing the doubled edge $\{A,B\}$ and the star
centered at $B$. Finally, at $\{A,B\}$ in $v_{11}$ the least right-hand sides
in \rowid{7}--\rowid{10} are $7,8,7,15$, respectively. The two
orientations of \rowid{11} give $12$ and $16$, with $2x_{\{A,B\}}=12$.

For each $j$, the other $209$ inequalities stay strict near $v_j$.
From \cref{sec:complete}, $C_5$ contains a relative neighborhood of $v_j$
in the equality hyperplane of \rowid{$j$}. The resulting face has dimension
fourteen and is a facet. A small step across the hyperplane violates only
\rowid{$j$}, proving necessity. Relabeling gives both results for all $210$ inequalities.
This finishes the proof of \cref{thm:main}.\hspace*{\fill}\nobreakspace\IEEEQED\par
\endgroup

\subsection{Separation from Earlier Inequalities}\label{sec:separation}
\begin{proposition}\label[proposition]{prop:sep}
Even taken together, the fractional covers of \cref{lem:singleton} on
every subsystem and the four-party rank inequalities on every grouping
do not imply \rowid{11} as linear constraints on $x$.
\end{proposition}
\begin{IEEEproof}
For distinct $i,j\in\{C,D,E\}$ consider the formal vector
\begin{equation}\label{eq:bad}
 x_{\{A\}}=x_{\{B\}}=3,\qquad x_{\{A,B\}}=6,\qquad
 x_{\{i\}}=x_{\{B,i\}}=2,\qquad x_{\{A,i\}}=x_{\{i,j\}}=4 .
\end{equation}
Here \rowid{11} would require $12\le9$. We examine the two classes of
earlier bounds one at a time.

\emph{Subsystem covers.}
For each $I$ we verify \eqref{eq:singleton} for the vector in \eqref{eq:bad}. Unlisted weights are zero.
\begin{itemize}
\item If $x_I=0$, zero weights suffice. If $x_I=2$, put two units on
any site in $I$. Every nonempty subset of this proper set has value
at least two.
\item If $x_I=3$, put three units on the singleton when $|I|=1$.
Otherwise $I$ contains $\{C,D,E\}$. Put one unit on each of $C,D,E$.
A subset containing all three has value at least three, and every
other subset gets at most two.
\item If $x_I=4$, put two units on each of the two sites of
$I\setminus\{B\}$. These form a pair $\{A,i\}$ or $\{i,j\}$ of value four.
A subset containing both is that pair or $I$ itself.
\item If $x_I=6$, then $I=\{A,B\}$ or $\{C,D,E\}$. Split six uniformly over $I$.
On $\{A,B\}$ each singleton has value three. On $\{C,D,E\}$ the singletons
have value two and the pairs have value four.
\end{itemize}
Summing with the cover coefficients establishes all fractional-cover bounds.
For $I=\bigsqcup_{k\in K} I_k$, summing the weights in each block gives the same bounds for unions of blocks.

\emph{Grouped four-party inequalities.}
For two cuts $s\mid s\comp$ and $t\mid t\comp$ and a nonempty cell $u$ of their
common refinement, the tests of~\cite{CHLW,SCSH} are
\begin{equation}\label{eq:group}
 x_{s\triangle t}\le x_s+x_t,\qquad x_u\le x_s+x_t,\qquad
 2x_u\le x_s+x_t+x_{s\triangle t}.
\end{equation}
Choose the sides $s,t$ disjoint from $u$. Then $s\cup t=u\comp$, and therefore $s,t$ cover
$u\comp$ once or more. Adding $s\triangle t$ covers every site of
$u\comp$ exactly twice. The subsystem bounds therefore prove both
cell inequalities.

For the first inequality, distinct nontrivial cuts have $x_s+x_t\ge4$.
Only $s\triangle t=\{A,B\}$ up to complementation needs attention.
On cuts, symmetric difference with $\{A,B\}$ swaps $\{A\}$ with $\{B\}$,
$\{A,i\}$ with $\{B,i\}$ and $\{i\}$ with $\{j,k\}$ for $\{i,j,k\}=\{C,D,E\}$. Each pair
of values sums to six. Trivial or repeated cuts give tautologies.
It follows that the vector satisfies all the stated tests but violates \rowid{11},
so it cannot be a log-rank vector.
\end{IEEEproof}

\begin{remark}[Exact partitions and covers]\label[remark]{rem:partitions}
The inequalities following from Gromov's tensorial reduction inequality~\cite[Sec.~5.8]{Gromov} using exact fractional partitions,
even together with the grouped inequalities \eqref{eq:group}, do not imply \rowid{4}. From \cref{thm:main-facets}, its facet normal spans
an extreme ray of $C_5^*$. As the partition polytopes have finitely many
vertices, implication would call for a proportional row.
After canceling any target term and normalizing, \rowid{4} assigns weight
$1/2$ to each of $\{C,D,E\}$, $\{B,D,E\}$ and $\{B,C,E\}$ on $\{B,C,D,E\}$, giving $E$ total weight $3/2$.
The triples have symmetric difference $\{E\}$, whereas the three positive cuts
in the last inequality of \eqref{eq:group} have trivial symmetric difference up to complementation.
From \cref{lem:singleton,prop:sep}, fractional covers
and \eqref{eq:group} together yield every facet except the orbit of \rowid{11}.
\end{remark}

\section{Conclusion}
The eleven families in \cref{tab:facets} describe the facets of $C_5$ and,
by \cref{cor:renyi}, all homogeneous linear R\'enyi-0 inequalities on
four parties. The factor of two in \rowid{11} comes from counting $H_{\{B\}}$ twice
after filtering. In the converse, \cref{lem:ab} applies \rowid{11} to split
$x_{\{A,B\}}$ between $A$ and $B$. As \cref{prop:sep} confirms, the earlier inequalities
alone cannot guarantee this step. \Cref{lem:y,prop:pair} then turn the split into
the six edge weights in \cref{fig:paircuts}(a).

For every $x\in C_5$ and every positive integer $L$, the graph construction
provides a tensor $X_L$ such that
\[
 \frac{x(X_L)}{L}\longrightarrow x \quad\text{as }L\to\infty.
\]
Whether a single tensor can realize a given tuple of fifteen positive integer
Schmidt ranks exactly is a separate question.

\section*{Acknowledgment}
The author established the research, developed the framework, and derived the results. Large language models were used for literature research, information retrieval and  technical proofreading. Remote viewing techniques were employed as a personal exploratory practice to inform decision-making, explore the underlying order of nature, and pursue wisdom. All mathematical results were established through rigorous mathematical reasoning and are independently verifiable.


\begin{thebibliography}{10}
\bibitem{Schrijver}
A.~Schrijver, \emph{Theory of Linear and Integer Programming}.
Chichester, U.K.: Wiley, 1986.

\bibitem{LMW}
N.~Linden, M.~Mosonyi, and A.~Winter, ``The structure of R\'enyi entropic inequalities,''
\emph{Proc. R. Soc. A}, vol. 469, no. 2158, 2013, Art. no. 20120737, doi: \href{https://doi.org/10.1098/rspa.2012.0737}{10.1098/rspa.2012.0737}.

\bibitem{CHLW}
J.~Cadney, M.~Huber, N.~Linden, and A.~Winter, ``Inequalities for the ranks of multipartite quantum states,''
\emph{Linear Algebra Appl.}, vol. 452, pp. 153--171, 2014, doi: \href{https://doi.org/10.1016/j.laa.2014.03.035}{10.1016/j.laa.2014.03.035}.
Section and theorem numbers refer to \arxiv{1308.0539v1}.

\bibitem{SCSH}
Z.~Song, L.~Chen, Y.~Sun, and M.~Hu, ``Proof of a conjectured 0-R\'enyi entropy inequality with applications to multipartite entanglement,''
\emph{IEEE Trans. Inf. Theory}, vol. 69, no. 4, pp. 2385--2399, 2023, doi: \href{https://doi.org/10.1109/TIT.2022.3227914}{10.1109/TIT.2022.3227914}.
Equation numbers refer to \arxiv{2105.07679v1}.

\bibitem{Gromov}
M.~Gromov, ``Entropy and isoperimetry for linear and non-linear group actions,''
\emph{Groups Geom. Dyn.}, vol. 2, no. 4, pp. 499--593, 2008, doi: \href{https://doi.org/10.4171/GGD/48}{10.4171/GGD/48}.

\bibitem{MT}
M.~Madiman and P.~Tetali, ``Information inequalities for joint distributions, with interpretations and applications,''
\emph{IEEE Trans. Inf. Theory}, vol. 56, no. 6, pp. 2699--2713, 2010, doi: \href{https://doi.org/10.1109/TIT.2010.2046253}{10.1109/TIT.2010.2046253}.

\bibitem{LR}
E.~H.~Lieb and M.~B.~Ruskai, ``Proof of the strong subadditivity of quantum-mechanical entropy,''
\emph{J. Math. Phys.}, vol. 14, no. 12, pp. 1938--1941, 1973, doi: \href{https://doi.org/10.1063/1.1666274}{10.1063/1.1666274}.

\bibitem{CVZ}
M.~Christandl, P.~Vrana, and J.~Zuiddam, ``Universal points in the asymptotic spectrum of tensors,''
2018, \arxiv{1709.07851v3}.

\bibitem{WDGC}
M.~Walter, B.~Doran, D.~Gross, and M.~Christandl, ``Entanglement polytopes: Multiparticle entanglement from single-particle information,''
\emph{Science}, vol. 340, no. 6137, pp. 1205--1208, 2013, doi: \href{https://doi.org/10.1126/science.1232957}{10.1126/science.1232957}. See also \arxiv{1208.0365}, supplementary material, Theorem~1.

\bibitem{SDW}
K.~Sakabe, M.~L.~Do\u{g}an, and M.~Walter, ``Strassen's support functionals coincide with the quantum functionals,''
2026, \arxiv{2601.21553v2}.

\end{thebibliography}
\end{document}